\documentclass[11pt,a4paper]{article}

\usepackage[a4paper, total={6.5in, 9.9in}]{geometry}
\usepackage[utf8]{inputenc}
\usepackage[T1]{fontenc}
\usepackage{amsmath,amssymb,amsfonts}
\usepackage{graphicx}
\usepackage{booktabs}
\usepackage{float}
\usepackage{placeins}
\usepackage{xcolor}
\usepackage{caption}
\usepackage[caption=false]{subfig}
\usepackage{newfloat}
\usepackage[super,sort&compress,comma]{natbib}
\usepackage{hyperref}
\usepackage{cleveref}
\hypersetup{colorlinks,citecolor=blue,linkcolor=blue}
\DeclareFloatingEnvironment[fileext=lofed, name={Extended Data Fig.}, placement=htbp]{edfigure}
\DeclareFloatingEnvironment[fileext=loted, name={Extended Data Table}, placement=htbp]{edtable}
\DeclareFloatingEnvironment[fileext=lofsi, name={Supplementary Fig.}, placement=htbp]{sifigure}
\DeclareFloatingEnvironment[fileext=lotsi, name={Supplementary Table}, placement=htbp]{sitable}
\newsubfloat{edfigure}

\DeclareCaptionLabelSeparator{naturepipe}{ $|$ }
\crefname{figure}{Fig.}{Figs.}
\Crefname{figure}{Fig.}{Figs.}
\crefname{table}{Table}{Tables}
\crefname{edfigure}{Extended Data Fig.}{Extended Data Figs.}
\Crefname{edfigure}{Extended Data Fig.}{Extended Data Figs.}
\crefname{edtable}{Extended Data Table}{Extended Data Tables}
\Crefname{edtable}{Extended Data Table}{Extended Data Tables}
\crefname{sifigure}{Supplementary Fig.}{Supplementary Figs.}
\Crefname{sifigure}{Supplementary Fig.}{Supplementary Figs.}
\crefname{sitable}{Supplementary Table}{Supplementary Tables}
\Crefname{sitable}{Supplementary Table}{Supplementary Tables}

\begin{document}

\title{Zero-sum or free lunch? \\ Framing the green transition in Brazil}
\vspace{5 mm}
\author{Adam Aboobaker$^{1,2}$ \quad Lilian N. Rolim$^{3,4}$ \bigskip \\ Gilberto T. Lima$^{5}$ \quad Marwil J. Davila-Fernandez$^{6,*}$}
\date{}
\maketitle

{\renewcommand{\thefootnote}{}\renewcommand{\footnoterule}{\noindent\rule{0.4\textwidth}{0.4pt}\vspace{2pt}}
\footnotetext{\hspace{-2.2em}
$^1$Global Development Institute, University of Manchester, United Kingdom \\
$^2$Southern Centre for Inequality Studies, University of the Witwatersrand, South Africa\\
$^3$Instituto de Economia, Universidade Estadual de Campinas (UNICAMP), Brazil\\
$^4$Forum for Macroeconomics and Macroeconomic Policies (FMM) Fellows, Germany\\
$^5$Department of Economics, University of São Paulo\\
$^6$Department of Economics, Colorado State University\\
$^*$Corresponding author. e-mail: m.davilafernandez@colostate.edu}
\addtocounter{footnote}{-1}}

\IfFileExists{main_fig3_beliefs_and_ideology.pdf}{}{\begin{center}\fbox{\parbox{0.9\textwidth}{\textcolor{red}{\textbf{Figure files not found.} Upload all the files (figures, tables, references.bib) into the same Overleaf project as main.tex, with no subfolders.}}}\end{center}}

\begin{abstract}
How climate policies are communicated matters for public support. Communicators can frame the transition as a `free lunch' of shared benefits or as `zero-sum', with winners and losers. We test which works better in a pre-registered experiment using face-to-face street interviews during COP30 in Brazil. We randomly and evenly assigned 840 adults in São Paulo City, where climate acceptance is known to be high, to either framing video or a no-video control. Contrary to our hypothesis, the frames did not differ on indices of concern, burden sharing, willingness to adjust or climate voting. However, versus the free-lunch frame, the zero-sum message reduced the share believing firms are doing something on climate change by 16--19 percentage points, robust to multiple-testing correction. Among well-informed respondents, it also reduced willingness to adjust behaviour relative to the control. Free-lunch messages may breed complacency about corporate action; zero-sum framing may demobilise the informed.
\end{abstract}

\newpage

Public opinion shapes climate policy. Governments hesitate to implement measures when they expect strong opposition \citep{Drews2016ClimatePolicySupport,kaiser2023supporting,campiglioetal2024}. While general support for climate action appears broad \citep{Andre2024ClimateAction}, concrete policy proposals receive considerably less support \citep{Bretter2025ClimatePolicy,Savin2026ClimatePolicy}. Beliefs about others' attitudes add a further complication. People around the world systematically underestimate their peers' willingness to act on climate change, and this pluralistic ignorance can undermine collective action \citep{Andre2024ClimateAction,Drews2022CarbonTaxation}. Understanding how climate communication shapes beliefs about others is therefore important for building public support. One view advocates for emphasising its potential to generate co-benefits and create win-win situations. Calls for ``Green Deals'', for instance, frequently highlight precisely those socio-economic gains \citep{Rodrigues2026,Gustafson2019,Zhong2024,Johnstone2022,Dubsky2025}. An alternative view holds that the transition inevitably creates distributional conflicts, producing winners and losers across social and economic lines \citep{hochstetler2020political}. From this perspective, making these trade-offs explicit may be more effective at mobilising people.

Policy support depends on climate awareness and also on specific perceptions of policy effectiveness, costs and benefits. In a survey of 40,000 respondents across 20 countries, \cite{dechezlepretre2025fighting} find that support depends on whether people believe a policy is effective, harms low-income households, or harms their own household. Similarly, \cite{kudrnac2025perceived} show that support relates more strongly to perceived benefits than to perceived costs. However, evidence on whether framing changes support is mixed. In two survey experiments, \cite{bernauer2016simple} find that framing climate policy around co-benefits such as green jobs, innovation and health does not increase support relative to conventional climate-risk framing. By contrast, \cite{spence2010framing} show that messages emphasising the societal gains from mitigation generate more positive attitudes than messages emphasising losses.

\textit{Protection Motivation Theory} provides a framework for understanding these competing predictions \citep{rogers1975protection,rogers1983cognitive}. It distinguishes threat appraisal, which concerns the severity and likelihood of a hazard, from coping appraisal, which concerns the effectiveness of a response, one's ability to implement it, and its associated costs. A free-lunch frame emphasises the benefits of climate action and may strengthen beliefs about response efficacy while reducing perceived costs. A zero-sum frame, by contrast, makes distributional trade-offs more salient, but it may also heighten threat appraisal by making the stakes of the transition more visible. Evidence from other domains suggests that both appraisals shape preventive behaviour, although coping appraisal may be somewhat more influential \citep{bamberg2017threat}. Outcome efficacy and self-efficacy are also among the strongest predictors of adaptation behaviour \citep{vanvalkengoed2019meta}. Consistent with this reasoning, a conjoint experiment with 7,500 adults in five countries finds that positive framing increases support for mitigation policies \citep{dasandi2022positive}. Psychological evidence thus appears to favour the free-lunch frame.

There is a political-economy argument, however, suggesting that zero-sum framing may resonate with existing preferences over redistribution. Zero-sum thinking, the belief that gains for one group come at the expense of another, is strongly associated with support for redistribution and affirmative action in a survey of 20,400 US residents \citep{chinoy2026zerosum} (see also \citealp{GavriletsandSeabright2025,nageebetal2025}). Support for progressive climate policy may likewise reflect redistributive preferences, as such policies can involve accepting personal costs or imposing costs on high emitters to generate collective benefits. Making these distributional stakes explicit may therefore increase support among people who favour redistribution, while leaving others unmoved \citep{aasen2018public}. Yet a short message may be insufficient to shift beliefs or intended behaviour when attitudes are rooted in longstanding ideological positions \citep{bernauer2016simple,chinoy2026zerosum}. The effects of framing may consequently depend on pre-existing beliefs and preferences, rather than producing uniformly positive responses.

Brazil, in general, and São Paulo City, in particular, offer a relevant context for examining these competing arguments. This country has been relatively successful compared with other developing countries in promoting the transition in a technical and depoliticised way, avoiding, to some extent, its distributional conflicts \citep{hochstetler2025energy}.  Yet entrenched interests, including agribusiness, oil and manufacturing, pose substantial challenges. Emphasising co-benefits alone may therefore obscure conflicts rather than help confront them through democratic channels. As Latin America's most populous city and a historic industrial hub, São Paulo has long been central to worker-centred politics in Brazil. The Workers' Party (Partido dos Trabalhadores, PT) emerged from labour organising in the industrial region of Greater São Paulo. Extreme income inequality, racial stratification, the growing political influence of evangelical Christianity and broader political polarisation further make the city a relevant context for examining communication strategies to build public support for the climate transition \citep{hochstetler2017}.

Middle-income megacities such as São Paulo remain comparatively understudied in research on climate-policy attitudes, which concentrates heavily on the United States and Europe, relying relatively little on face-to-face interviews in public spaces \citep{Savin2020,Boso2025,Yang2026,Mewes2024,DREWS2022107507,BENDZ2025100750}. Our study contributes to emerging evidence that policy support for climate policy and its ideological drivers differ substantially between the Global North and the Global South \citep{Bretter2025ClimatePolicy}. Insights from São Paulo City may also be relevant to other large, unequal and relatively industrialised cities in developing countries, including Johannesburg and Mexico City.

Here we test these competing arguments using a pre-registered survey experiment with 840 adults interviewed face-to-face in public spaces across São Paulo City during the period of COP30 (November 2025). Respondents were randomly assigned to a video framing the energy transition as a free lunch, a video framing it as zero-sum, or a no-video control. The two frames did not differ on the four pre-registered outcome indices. However, relative to the free-lunch frame, the zero-sum frame reduced the share of respondents who believed that Brazilian and foreign firms are acting on climate change, a result robust to correction for multiple testing. Because perceived corporate action is a belief about others' behaviour, this finding links framing to the pluralistic ignorance problem outlined above. It suggests that messages emphasising the benefits of the transition may reinforce beliefs that firms are already taking climate action, whereas messages highlighting distributional conflict may challenge such perceptions.

\section*{Results}

We report the results in five steps, which follow the subsections below. First, we describe the sample and the baseline level of climate concern. Second, we test the pre-registered hypothesis on the four outcome indices. Third, we report the effects on individual beliefs, including whether other actors are doing something on climate change. Fourth, we examine whether the effects differ by 2022 presidential vote and by prior climate awareness. Fifth, we test the robustness of these results. All estimates come from ordinary least squares regressions with pre-treatment controls and heteroskedasticity-robust standard errors. We correct for multiple testing with the Benjamini--Hochberg procedure.

\subsection*{The pre-registered experiment}

\begin{figure}[tbp]
\centering\includegraphics[width=1\textwidth]{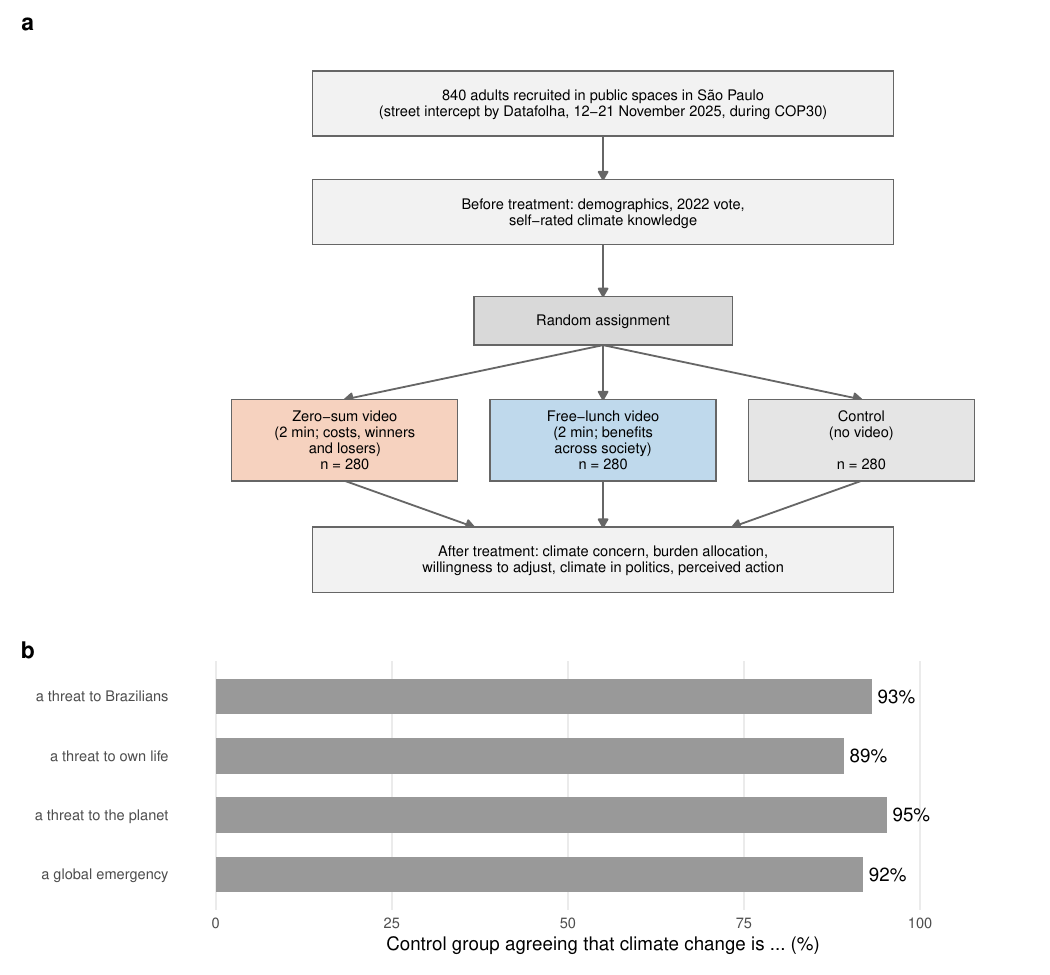}
\caption{\textbf{Design of the experiment and baseline climate concern.}
\textbf{a}, Interview structure. Respondents were identified via street recruitment in public spaces within 78 distinct districts of São Paulo City (12--21 November 2025, during COP30). Pre-treatment questions were then asked. After this, respondents were randomly assigned to one of three arms (with an equal split). Questions on key outcomes of interest then followed the respective video or allocation into the control group. \textbf{b}, Share of individuals within the control group in agreement that climate change is a threat to Brazilians, to their own life and to the planet, and is a global emergency.}
\label{fig:design}
\end{figure}

Datafolha enumerators interviewed 840 adults in 78 districts of São Paulo City between 12 and 21 November 2025, during COP30 in Belém (\cref{fig:design}[a]; \cref{fig:ed_maps}). Respondents first answered questions about their demographics, their vote in the 2022 presidential election, and how well informed they consider themselves about climate change. Then, they were randomly assigned to one of three arms of 280 respondents each: a two-minute zero-sum video, a two-minute free-lunch video, or no video. Pre-treatment characteristics are balanced across arms (\cref{tab:ed_balance}). Because assignment was random, differences in outcomes between arms identify the causal effects of the frames.

The pre-registration specified the hypothesis, the four outcome groups, the three arms, the sample size, and the exclusion rules. We report the four groups as indices (\cref{fig:preregistered}) and the items that cannot enter an index separately (\cref{fig:what_messages_move}); the heterogeneity analyses were not pre-specified and are described in our Methods section. Results for all outcomes are reported in \cref{fig:ed_all_outcomes} and in the Supplementary Information appendices.

Brazil is widely regarded as a country with a broad public consensus on the relevance of climate change \citep{dechezlepretre2025fighting,UNDP2024,WRP2024}, and our São Paulo City sample shows the same pattern. In all three arms, at least 90\% of respondents agreed that climate change poses a threat to Brazilians, and more than 85\% agreed that it poses a direct threat to their own lives. In the control group, 89--95\% agreed with each of our four measures of concern (\cref{fig:design}[b]). This widespread concern is encouraging, but it also creates a ceiling effect. Our concern outcomes have little variation, so any frame has limited scope to increase concern further.

\subsection*{Pre-registered outcomes}

\begin{figure}[tbp]
\centering\includegraphics[width=\textwidth]{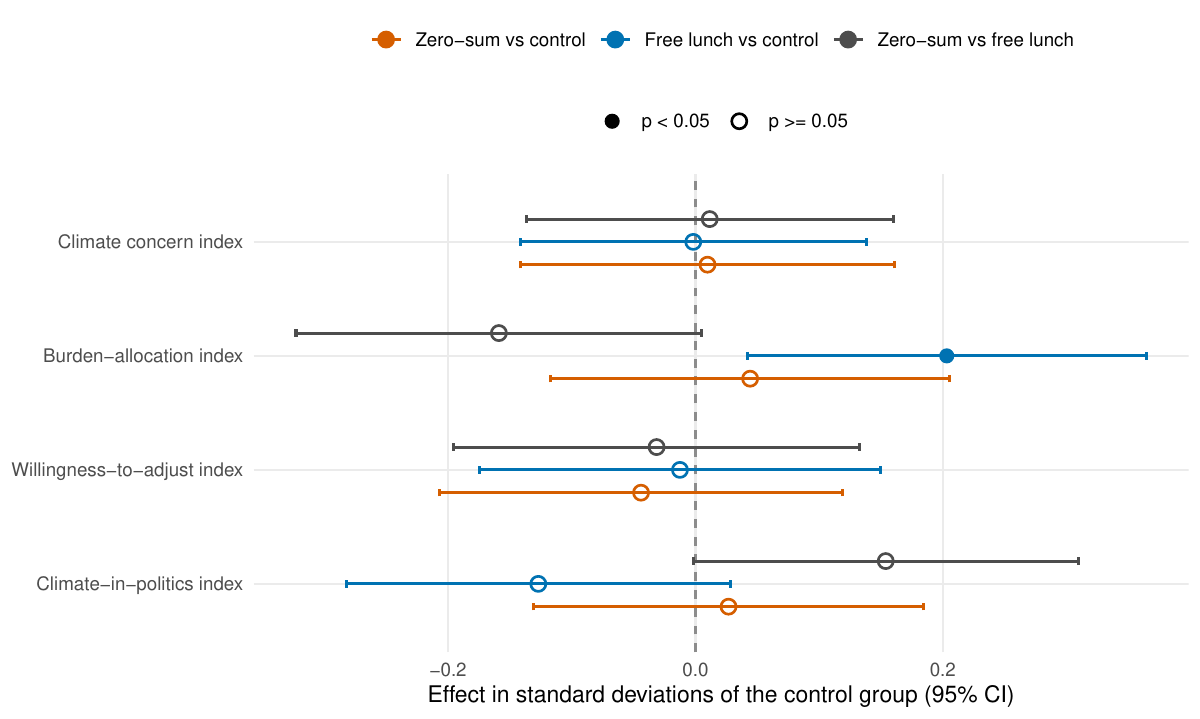}
\caption{\textbf{Effects on the four pre-registered outcome families.}
Each index is an inverse-covariance-weighted average of the outcomes in one pre-registered family, standardised to mean 0 and s.d.\ 1 in the control group; higher values are more supportive of climate action. Climate concern: threat to Brazilians, to own life and to the planet, global emergency, and the severity of each threat (7 items). Burden allocation: responsibility of high-income people, rejection of responsibility of low-income countries, preference for collective over individual action, and disproportionate impact on low-income people (4 items). Willingness to adjust: willingness to pay more for sustainable products, six items on paying 10\% more (coded for all respondents), accepting a 10\% pay cut, choosing a green job paying 10\% less, and restricting meal vouchers to sustainable products (10 items). Climate in politics: importance of climate in the next presidential vote, following international agreements, and prioritising the environment over the economy (3 items). Points are OLS estimates with pre-treatment controls; bars are 95\% confidence intervals from HC2 robust standard errors. Filled points, $p < 0.05$; open points, $p \ge 0.05$. Vermillion, zero-sum versus control; blue, free lunch versus control; grey, zero-sum versus free lunch (the pre-registered contrast). $n = 832$--$840$.}
\label{fig:preregistered}
\end{figure}

Our pre-registered hypothesis was that the zero-sum frame would outperform the free-lunch frame across four outcome groups: climate concern, the distribution of adjustment burdens, willingness to change consumption and job, and the role of climate in politics. We summarise each group with an inverse-covariance-weighted index in control-group standard deviations (\cref{fig:preregistered}; \cref{tab:ed_indices}). The data do not support this hypothesis. The two frames did not differ significantly on any of the four indices.

For climate concern and willingness to adjust, the differences are close to zero and precisely estimated. The 95\% confidence intervals exclude differences larger than 0.20 standard deviations. For the other two indices, the differences go in opposite directions and are close to significance. Relative to the free-lunch frame, the zero-sum frame scored 0.16 standard deviations lower on burden allocation and 0.15 standard deviations higher on climate in politics. Relative to the control, the free-lunch frame increased the burden-allocation index by 0.20 standard deviations, but this effect does not survive correction for multiple testing. Randomisation-inference $p$-values give the same conclusions (\cref{tab:ed_indices}). Although these index differences are not individually significant, their directions form a consistent pattern. The free-lunch frame moved respondents towards fair burden sharing but, if anything, lowered the role of climate in their vote; the zero-sum frame did the opposite. We return to this pattern below, because it agrees with the effects of the frames on beliefs about whether firms act.

\subsection*{{Framing effects on beliefs}}

\begin{figure}[htbp]
\centering\includegraphics[width=\textwidth]{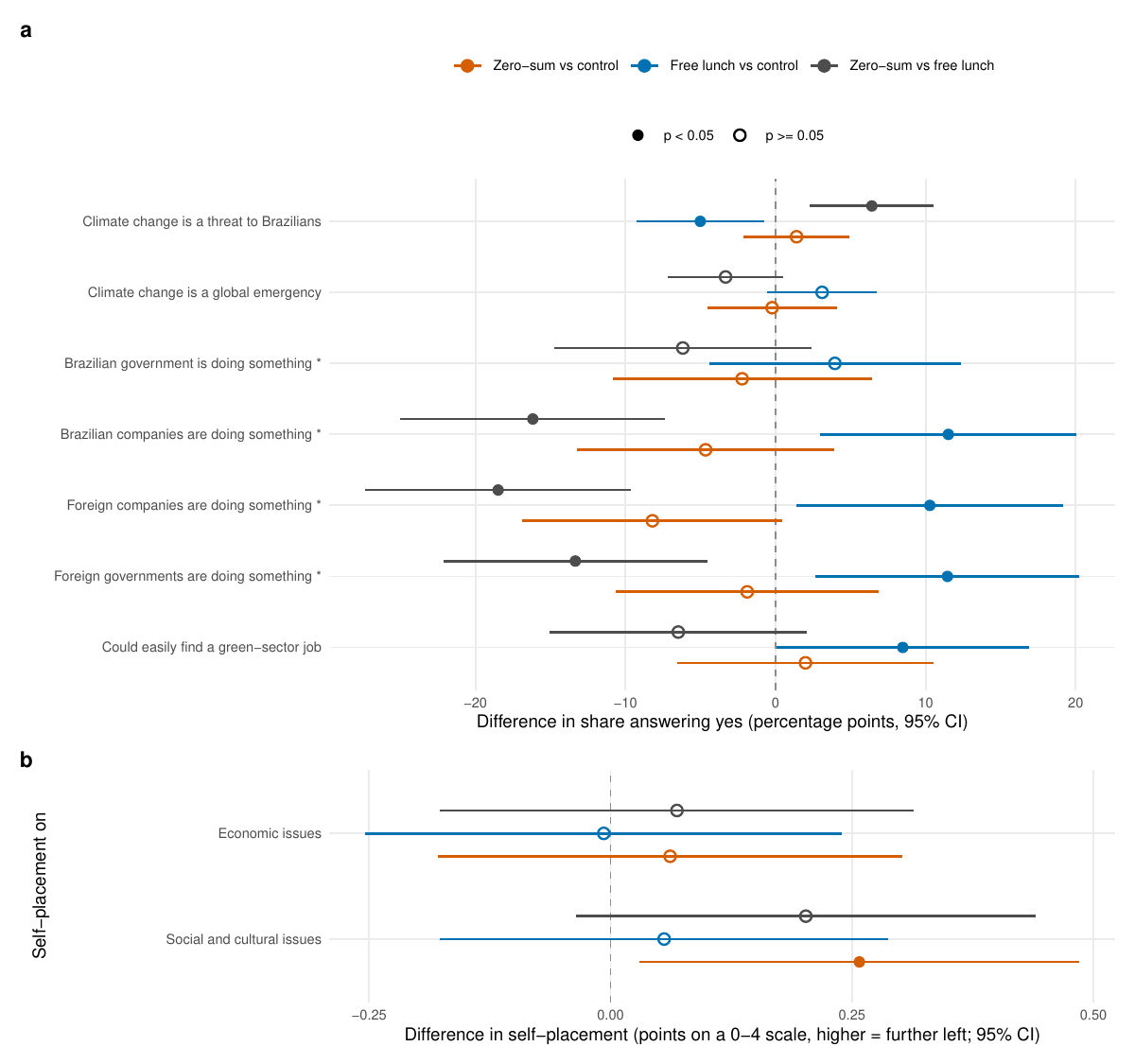}
\caption{\textbf{Effects on perceived threat, perceived institutional action, green-job optimism and left--right self-placement.}
\textbf{a}, Differences in the share answering yes (percentage points) for zero-sum versus control (vermillion), free lunch versus control (blue) and zero-sum versus free lunch (grey). Points are OLS estimates with pre-treatment controls; bars are 95\% confidence intervals from HC2 robust standard errors. Filled points, $p < 0.05$; open points, $p \ge 0.05$. *, asked only of respondents who described climate change as a global emergency.
\textbf{b}, Differences in self-placement on economic and on social and cultural issues, on 0--4 scales coded so that higher values are further to the left; same colours, symbols and estimation as in a.
$n = 693$--$834$ depending on the outcome.}
\label{fig:what_messages_move}
\end{figure}

The clearest and most stable effects of the frames were on beliefs about whether other actors are doing something on climate change (\cref{fig:what_messages_move}[a]). Relative to the zero-sum frame, the free-lunch message increased the share of respondents who said that Brazilian companies are acting on climate change by 16 percentage points, and the share who said that foreign companies are doing the same by 18.5 percent. Both differences are robust to correction for multiple testing. The difference for foreign governments was 13 percentage points, and the frames did not differ on the Brazilian government. Relative to the control, the free-lunch frame increased these shares by 10--12 percentage points. These effects are robust to alternative specifications (\cref{fig:ed_robustness}) but not to correction for multiple testing, so we treat them as suggestive. We asked these items only to respondents who described climate change as a global emergency ($n = 693$--$725$). This share did not differ significantly between the two frames, so the filter is unlikely to explain the results. One interpretation is that the free-lunch frame made respondents more confident that firms already act on climate change.

The messages also affected perceived threat. Relative to the free-lunch frame, the zero-sum increased the share of respondents who said that climate change is a threat to Brazilians by 6.4 percentage points. This difference comes mainly from the free-lunch treatment, which lowered perceived threat by 5 percentage points relative to the control. The free-lunch frame also increased by 8.5 percentage points the share of respondents who said that they could easily find a job in the green sector. Neither of these two effects survives correction for multiple testing. But together with the results on firms, they suggest a consistent pattern. Relative to the control, respondents who saw the free-lunch frame perceived less threat, more opportunity, and more action by firms. The frames thus changed perceived threat and beliefs about other actors, but neither frame changed willingness to adjust (\cref{fig:preregistered}). Beliefs about the climate problem moved, but intended behaviour did not.

The frames also had some effect on the ideological position of respondents (\cref{fig:what_messages_move}b). Relative to the control, the zero-sum frame moved respondents 0.26 points further to the left on social and cultural issues, on a 0--4 scale. The share of respondents who placed themselves on the left (3--4) increased by 11 percentage points, from 30\% to 41\%. The share who placed themselves on the right (0--1) decreased by 9 percentage points, to 32\%. This effect is robust to alternative specifications (\cref{fig:ed_robustness}), but not to correction for multiple testing. It does not differ significantly by 2022 presidential vote, education, gender, income, or climate awareness. The frames did not change self-placement on economic issues.

\subsection*{Prior awareness and voting}

\begin{figure}[htbp]
\centering\includegraphics[width=\textwidth]{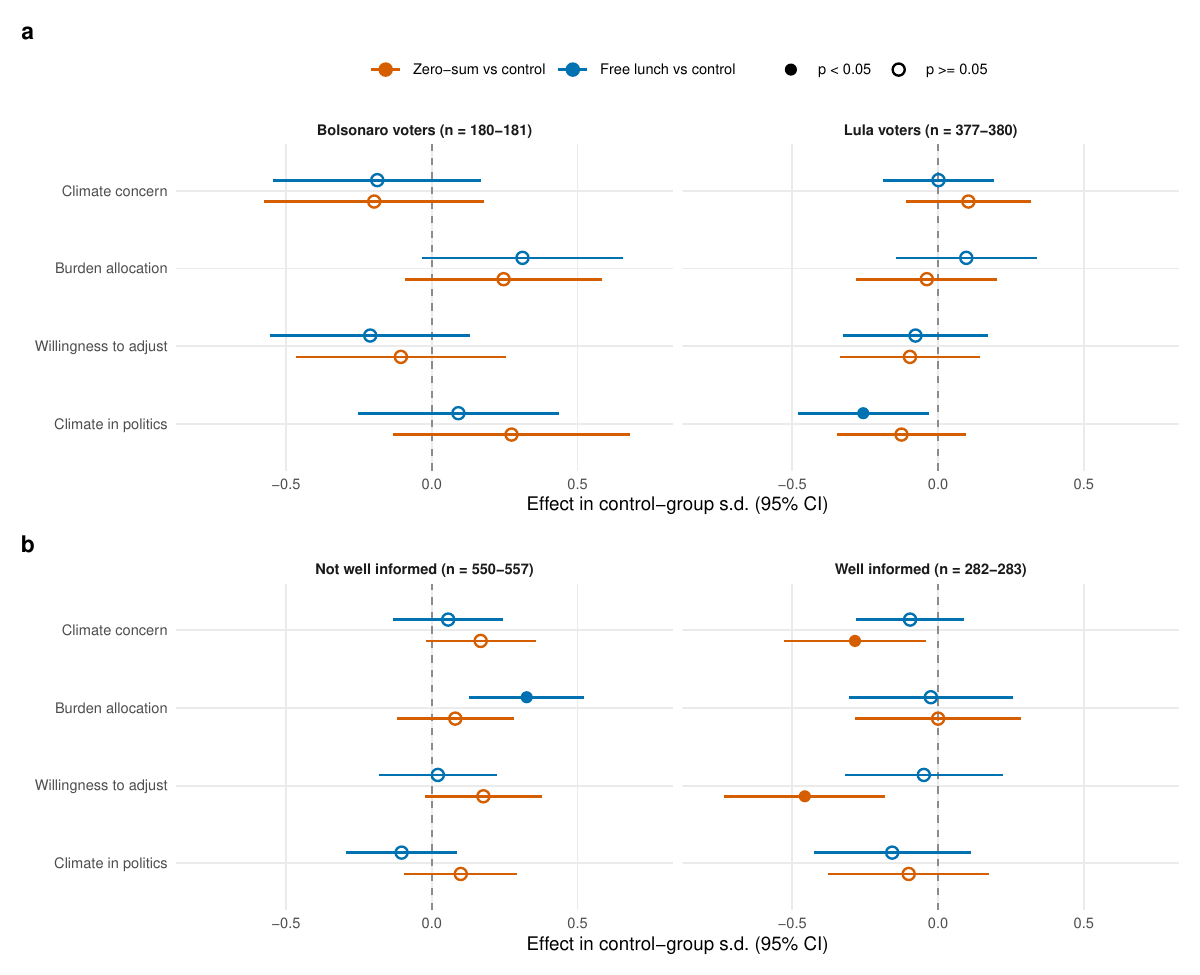}
\caption{\textbf{Treatment effects on the pre-registered indices by 2022 presidential vote and by prior climate awareness.}
\textbf{a}, Respondents who reported voting for Bolsonaro or Lula in the second round of the 2022 presidential election. \textbf{b}, Respondents who described themselves as well informed about climate change, and all others (exploratory; not pre-registered). Both characteristics were measured before treatment. Estimates come from OLS models interacting treatment with the characteristic, with pre-treatment controls and HC2 robust standard errors; bars are 95\% confidence intervals. Filled points, $p < 0.05$; open points, $p \ge 0.05$. Indices are in control-group standard deviations (definitions in \cref{fig:preregistered}). Vermillion, zero-sum versus control; blue, free lunch versus control. Sample sizes for each group are shown in the panel headers; both panels use the same horizontal scale. Tests of the differences between groups are reported in \cref{fig:ed_heterogeneity_all}.}
\label{fig:who_responds}
\end{figure}

Climate change awareness can moderate how people respond to communication. \cite{baiardi2025works} show that energy policies are ineffective, or even counterproductive, in low-awareness environments, and \cite{baiardi2023what} documents that the framing of the problem and its solutions mediates the relationship between awareness and policy support. Given the rise in political polarisation in Brazil, vote choice could also shape responses to the frames. We test both possibilities in analyses that were not pre-specified. We find no evidence that the effects differed between respondents who voted for left-wing candidate Lula and those who voted for the right-wing alternative Bolsonaro in 2022 (\cref{fig:who_responds}[a]; \cref{fig:ed_heterogeneity_all}), although the Bolsonaro group is small ($n = 180$). Prior awareness, which we measured before treatment, mattered more. Among the 282 respondents who described themselves as well informed about climate change, the zero-sum frame lowered willingness to adjust by 0.46 standard deviations relative to the control. Among the other respondents, the estimate was 0.18 standard deviations and not significant. The difference between the two groups is robust to correction for multiple testing. The zero-sum frame also lowered climate concern among the well-informed (\cref{fig:who_responds}[b]), but this difference does not survive the correction. A focus on trade-offs may thus demobilise people who already know the issue well, possibly because it raises the perceived costs of a response.

\subsection*{Robustness}

Our main findings do not depend on the choice of specification. They hold without controls, with survey weights, with standard errors clustered by district and with the pre-registered exclusions (\cref{fig:ed_robustness}). Randomisation-inference $p$-values give the same conclusions as conventional $p$-values (\cref{tab:ed_indices}). Because we test many outcomes, some results can be significant by chance. We therefore apply a Benjamini--Hochberg correction for the false discovery rate within each set of tests (Methods; \cref{tab:ed_multiple_testing}). Three results remain significant at $q < 0.05$. Relative to the free-lunch frame, the zero-sum frame lowered the share of respondents who said that foreign companies ($q = 0.005$) and Brazilian companies ($q = 0.017$) act on climate change. Among well-informed respondents, the zero-sum frame lowered willingness to adjust relative to the control, and this effect differs from the effect among other respondents ($q = 0.040$). Several other results are significant before correction but not after it, and we treat them as suggestive. These are the zero-sum effects relative to the free-lunch frame on perceived action by foreign governments and on perceived threat ($q = 0.062$ for both); the free-lunch effects relative to the control on perceived action by firms and governments ($q = 0.14$--$0.22$) and on the burden-allocation index ($q = 0.16$); and the leftward shift on social and cultural issues after the zero-sum frame ($q = 0.23$).

\section*{Discussion}

Contrary to our pre-registered hypothesis, framing the transition as a free lunch or as zero-sum did not significantly change how much residents of São Paulo City care about climate change, who they think should bear the burden of adjustment, what they would give up, or how much climate matters in their vote. The frames did, however, change beliefs about others. Relative to the zero-sum message, the free-lunch treatment made respondents more likely to believe that Brazilian and foreign firms are already doing something on climate change, a result robust to correction for multiple testing. It also lowered perceived threat, although this effect is only suggestive. Communication about the transition may thus change what people believe others do more easily than what people are willing to do themselves.


Three of our findings are worth comparing with the literature. First, the null result on our pre-registered outcomes agrees with \cite{bernauer2016simple}. Our fieldwork took place during COP30, when climate change was prominent in the news \citep{WWF2025, CNNBrasil2025, Folha2025}, and concern in our sample was already near-universal. In this context, a single short message has little room to change concern or intentions. Second, relative to the zero-sum video, the free-lunch video increased the share of respondents who believed that firms are acting on climate change. Research on pluralistic ignorance shows that people underestimate the willingness of their peers to act, and that this can reduce collective action\citep{Andre2024ClimateAction}. Our result points to a different risk for beliefs about institutions. Messages that suggest that climate action is feasible or already underway could weaken public pressure on firms. In our data, the stronger belief that firms are already doing something did not come with a higher willingness to act. Third, zero-sum messages can backfire among well-informed individuals. \cite{baiardi2025works} show that awareness shapes how people respond to climate policy. Our exploratory results suggest that awareness also shapes how people respond to communication. Frames that stress conflict may demobilise people who are already engaged, possibly because they raise the perceived costs of a response.


Our results suggest that neither frame is free of risk. Free-lunch messages may reassure people that firms already act on climate change. This reassurance could weaken public pressure on firms, especially where domestic or foreign corporate lobbying against climate policy constrains action. Zero-sum messages may demobilise people who are already well informed. Communicators who want to build support for the transition, for example for inclusive public green infrastructure, may need to combine a credible account of benefits with a clear account of who must act.

\FloatBarrier
\section*{Methods}

\subsection*{Fieldwork and sample}

Datafolha, one of Brazil's leading survey research firms, administered the survey in person between 12 and 21 November 2025. The target population was all residents of the city of São Paulo aged 18 and over. The sample was drawn in several stages. It first stratified the city by region, and then selected districts with probability proportional to size, followed by neighbourhoods and, within them, high-foot-traffic points where the interviews took place. The final sample covers 78 districts (\cref{fig:ed_maps}). At each point, enumerators selected respondents at random among passers-by, subject to quotas for gender and age group that match the adult population of the city (2022 IBGE Census). Datafolha also maintains a database of each interview point's profile and monitored the sample's characteristics during fieldwork.

Enumerators recorded answers on tablets with the SurveyToGo software, which sent them directly to the database. Datafolha checked about 20\% of all interviews for quality. Before the interview, enumerators told respondents the objectives of the survey and how it would be conducted. Participation was voluntary and based on free and informed consent, and each participant received a printed copy of the consent form (Termo de Consentimento Livre e Esclarecido). We guaranteed full confidentiality of responses and the anonymity of participants in any released data. The Brazilian National Committee for Ethics in Research (Comissão Nacional de Ética em Pesquisa, CONEP) approved the study (CAAE 85281524.9.0000.8142).

Many studies in this literature use online panels run by survey companies \citep{dechezlepretre2025fighting}. These companies recruit participants with targeted socioeconomic characteristics through online links, and they compensate participants with cash, charitable donations, or loyalty-programme points. We chose a different design for two reasons. First, to minimize coverage bias associated with online panels, particularly among lower-income and less-educated respondents, we conducted the survey in person. Datafolha selects interview points with probability proportional to size and respondents at random within quotas, which avoids the self-selection of opt-in online panels. The firm also has long experience of in-person surveys in Brazil. Second, Brazilian research ethics regulations place strict conditions on financial incentives in survey research. CONEP permits compensation only when it demonstrably respects the cultural, social, moral and religious values and customs of participants (Resolution CNS No. 510/2016, Art. 2--3, §XIII; Resolution CNS No. 466/2012, item II.10). In practice, this standard rules out the cash payments and similar incentives that online panels usually use.

Our design gives up the monetary incentives of experiments based on induced value theory, in which payoffs induce well-defined preferences and ensure incentive compatibility. But our outcomes are stated beliefs and intentions, which most survey experiments on policy support also measure without incentives. In exchange, the design has three advantages. First, respondents meet the message in the course of their daily lives, on their way to work, school or other activities, much as they meet public campaigns. Second, respondents are not self-selected panel members who seek compensation. Third, we collected the data during COP30, when climate change was prominent in public debate, so respondents processed the messages in a real information environment. These features bring our setting closer to how people meet climate communication than online panels or laboratory experiments.

\subsection*{Questionnaire and treatments}

We finalised the structure and content of the questionnaire after a workshop with stakeholders at the University of São Paulo in early 2025, which helped us identify the main topics. Besides the authors, the speakers were a representative of the United Nations (Economic Commission for Latin America and the Caribbean, ECLAC/UN), two representatives of industry (one from a Brazilian company and one from a multinational company), two labour union leaders, an officer from the Brazilian Ministry of Finance and a professor of economics. The workshop was open to a wider audience.

The questionnaire also adapts items from \cite{dechezlepretre2025fighting} and \cite{AndersonRobinson2024}. Before treatment, respondents answered questions on demographics, their vote in the 2022 presidential election, and how well informed they consider themselves about climate change. We then randomly assigned them to one of three arms. The first arm watched a two-minute video that presents the transition as a zero-sum process and emphasises its costs. The second arm watched a two-minute video that presents the transition as an opportunity with benefits across society, that is, a free lunch. The control arm watched no video. We produced both videos with the generative tool InVideo AI from scripts that we wrote, and we checked each video before fieldwork. After treatment, all respondents answered the outcome questions on climate change and questions on political preferences, current and expected income and expenditure, and socialisation. Datafolha prepared three versions of the questionnaire, one for each arm. Each version had 280 interviews. Each enumerator received an assignment grid that gave, for each interview point, the number of interviews and the profile of each respondent to approach: gender, age group, and questionnaire version.

The scripts of both videos are in the Supplementary Information. The interview ended with further sociodemographic questions, including religion, education and class. Some of our controls, including education, were thus measured after treatment. A two-minute video is unlikely to change these characteristics, and our main results hold without any controls (\cref{fig:ed_robustness}). All questions used a forced-choice format, which improves response quality and reduces bias \citep{Smyth2006}. Following the pre-registration, we flag responses completed in less than five minutes and answers of more than seven days to question P.3a, which asks: \textit{On average, how many times per week do you eat red meat, that is, beef or pork?} These rules flag five respondents. We report the full sample in the main text and apply the exclusions as a robustness check (\cref{fig:ed_robustness}).

\subsection*{Sampling locations}

Our respondents come from 78 districts of São Paulo City, which vary widely in income, racial violence, social infrastructure, school dropout rates, and exposure to pollution (\cref{fig:saopaulo_maps}). Exposure to emissions is highest in the central, high-income districts, which also record most reported cases of racial violence and discrimination \citep{NossaSaoPaulo2025}. Social infrastructure, measured by the number of public cultural facilities, is more unequally distributed across districts than income. School dropout rates show no clear spatial pattern.

\subsection*{Pre-registration}

We pre-registered the experiment on AsPredicted (\#256542; \url{https://aspredicted.org/7d4h5a.pdf}) on 6 November 2025, six days before data collection started on 12 November 2025. The primary hypothesis was that zero-sum communication strategies are more effective than free-lunch strategies in influencing stated environmental preferences across consumption, production and political domains. The pre-registration named four groups of dependent variables: the importance of climate change, which social groups should bear the burden of adjustment, willingness to adjust consumption and production behaviour, and climate change as a factor in voting behaviour. We summarise each group with an index (\cref{fig:preregistered}) and report separately the items that cannot enter an index (\cref{fig:what_messages_move}).

\subsection*{Outcome measures and coding}

We measured all outcomes after treatment, in the same order in all arms. Before treatment, we measured how well informed respondents consider themselves about climate change and how they perceive climate change in their daily life. \Cref{tab:ed_all_outcomes} lists every outcome with its scale and routing. We code ``don't know'' answers and refusals as missing.

Yes/no items are coded 1 for yes and 0 for no. Five-point agree--disagree items are rescaled to 0--4 and oriented so that higher values mean more support for climate action. For four statements, higher values mean stronger agreement: high-income people are primarily responsible for solutions, climate change affects low-income people more, climate issues will matter in the next presidential vote, and Brazil should follow international climate agreements. For three statements, higher values mean stronger disagreement: low-income countries are primarily responsible, solutions lie in individual rather than collective action, and the government should prioritise the economy over the environment. Agreement that the Brazilian political system works relatively well is also rescaled to 0--4, with higher values for stronger agreement. Self-placement on economic and on social and cultural issues is reversed to 0--4, so that higher values indicate positions further to the left.

We combine two follow-up questions with their filter questions, so that the result is defined for all respondents. Respondents who described climate change as a threat to Brazilians, to their own life or to the planet were asked how serious the threat is. The severity score is 0 if the respondent saw no threat, and 1, 2 or 3 for a threat that is not serious, somewhat serious or very serious. Respondents who would pay more for sustainable products were asked whether they would pay 10\% more for each of six products: food, electric cars, public transport, electricity, clothing and electronic devices. Each product item is 1 if the respondent would pay 10\% more for that product and 0 otherwise. The job-choice item is 1 for a green job that pays 10\% less and 0 for a conventional job. The ease of finding a job in the green sector is 1 for ``easily'' and 0 for ``with difficulty''. Expected net individual income in five years enters in natural logarithms.

Some items were asked of only part of the sample. The four items on whether the Brazilian government, Brazilian companies, foreign companies and foreign governments are doing anything about climate change were asked only of respondents who described climate change as a global emergency. The pay-cut and green-job items were asked only of respondents in work, the voucher item only of respondents in work who receive a food or meal voucher, and expected income only of respondents who reported a current income.

We build four indices, one for each pre-registered outcome group (\cref{fig:preregistered}). The climate concern index combines the three threat items, the global-emergency item and the three severity scores. The burden-allocation index combines three items on who or what should drive solutions and the item on the impact of climate change on low-income people. The willingness-to-adjust index combines seven items on paying more for sustainable products, two items on accepting a greener job and one item on restricting food or meal vouchers to sustainable products. The climate-in-politics index combines the items on the next presidential vote, international climate agreements and the priority of the economy over the environment. Following \cite{anderson2008multiple}, we standardise each item with the control-group mean and standard deviation, and weight it by the row sum of the inverse covariance matrix of the items in its group, so that highly correlated items receive less weight. Each respondent's index is the weighted average of the items that they answered, re-standardised to mean 0 and standard deviation 1 in the control group.

\subsection*{Estimation and inference}

We estimate the effects with ordinary least squares:
\begin{equation}
Y_i = \alpha + \beta_{\mathrm{ZS}}\,\mathrm{ZS}_i + \beta_{\mathrm{FL}}\,\mathrm{FL}_i + X_i'\gamma + \varepsilon_i,
\end{equation}
where $Y_i$ is an outcome for respondent $i$, $\mathrm{ZS}_i$ and $\mathrm{FL}_i$ indicate assignment to the zero-sum and free-lunch arms, and $X_i$ is a vector of controls. The coefficients $\beta_{\mathrm{ZS}}$ and $\beta_{\mathrm{FL}}$ are the effects relative to the control, and $\beta_{\mathrm{ZS}} - \beta_{\mathrm{FL}}$ is the difference between the two frames. For binary outcomes, the model is a linear probability model, and the coefficients are differences in shares. The controls are age, gender, education, income band, children, race/colour, employment, vote in the 2022 presidential election, self-assessed climate awareness and perceptions of climate change. Missing income (refused or don't know) is set to the sample mean and flagged with an indicator, so no respondent is dropped because of missing controls. Sample sizes vary across outcomes only because of ``don't know'' answers, refusals, and question routing (\cref{tab:ed_indices}). Our results hold without any controls (\cref{fig:ed_robustness}). We do not control for interview duration, because it is measured after treatment. Standard errors are heteroskedasticity-robust (HC2). We also compute randomisation-inference $p$-values from 2,000 re-randomisations that keep 280 respondents in each arm (\cref{tab:ed_indices}).

\subsection*{Multiple-hypothesis testing}

Our analysis includes tests on individual outcomes and on differences in effects between groups, so some results can be significant by chance. The four indices reduce this problem for the pre-registered hypothesis, because each index combines several outcomes into one test. We also adjust $p$-values with the Benjamini-Hochberg procedure, which is less conservative than family-wise corrections such as Holm's, and it is standard when the aim is to limit the share of false discoveries. We apply the procedure separately within three sets of tests: 12 tests on the indices, 102 tests on individual outcomes and 135 tests of differences in effects between groups. \Cref{tab:ed_multiple_testing} reports the $q$-value of every result with $p < 0.05$. A result with $q < 0.05$ remains significant when the false discovery rate is held at 5\%. This correction was not pre-specified (Pre-registration).

\subsection*{Heterogeneity}

We test whether the effects differ between groups. We interact the treatment indicators with one characteristic at a time:
\begin{equation}
Y_i = \alpha + \beta_{\mathrm{ZS}}\,\mathrm{ZS}_i + \beta_{\mathrm{FL}}\,\mathrm{FL}_i + \delta\,G_i + \theta_{\mathrm{ZS}}\,\mathrm{ZS}_i G_i + \theta_{\mathrm{FL}}\,\mathrm{FL}_i G_i + X_i'\gamma + \varepsilon_i,
\end{equation}
where $G_i$ indicates that respondent $i$ belongs to a group, and the coefficients $\theta_{\mathrm{ZS}}$ and $\theta_{\mathrm{FL}}$ measure how the effects differ for that group. We use five characteristics: vote in the 2022 presidential election (Lula or Bolsonaro), self-assessed climate awareness (well informed or not), education, gender, and household income. Each model keeps the other controls. Together, the five characteristics give 135 tests of differences in effects (\cref{fig:who_responds}; \cref{fig:ed_heterogeneity_all}).

\subsection*{Balance and robustness}

To test balance, we regress assignment to each arm on respondent characteristics (\cref{tab:ed_balance}). We test the robustness of the main findings to seven changes to the baseline specification, one at a time (\cref{fig:ed_robustness}): removing all controls, adding interview duration as a control, using conventional standard errors, applying the Datafolha survey weights, clustering standard errors by district, applying the pre-registered exclusions and, for outcomes asked of only part of the sample, coding the outcome for all respondents.



\section*{Acknowledgements}
This project was funded by the Economic and Social Research Council (grant number ES/\allowbreak Z504579/1), Fundação Instituto de Pesquisas Econômicas (FIPE), and Universidade de Campinas (UNICAMP) - FAEPEX (grant number 3786/25). We thank participants at workshops at the University of São Paulo and the University of Manchester for feedback at earlier stages of this project. We also thank Irene Mussio for feedback on survey design at an early stage.

\section*{Author contributions}

All authors conceived the study, organised the stakeholder workshops, and contributed to writing the manuscript. L.N.R. and G.T.L. obtained the required approvals from Brazilian authorities and managed the fieldwork with Datafolha. A.A. coordinated the main grant funding. L.N.R. and A.A. wrote the analysis code, and A.A. and M.D.F. ran the statistical analyses and led the literature review and the editing of the manuscript.

\section*{Competing interests}
The authors declare no competing interests.

\bibliographystyle{unsrtnat}
\bibliography{references}

\appendix

\clearpage
\section{Extended Data}

\begin{edfigure}[htbp]
  \centering
  \subfloat[Pollutant exposure]{%
    \includegraphics[width=\textwidth]{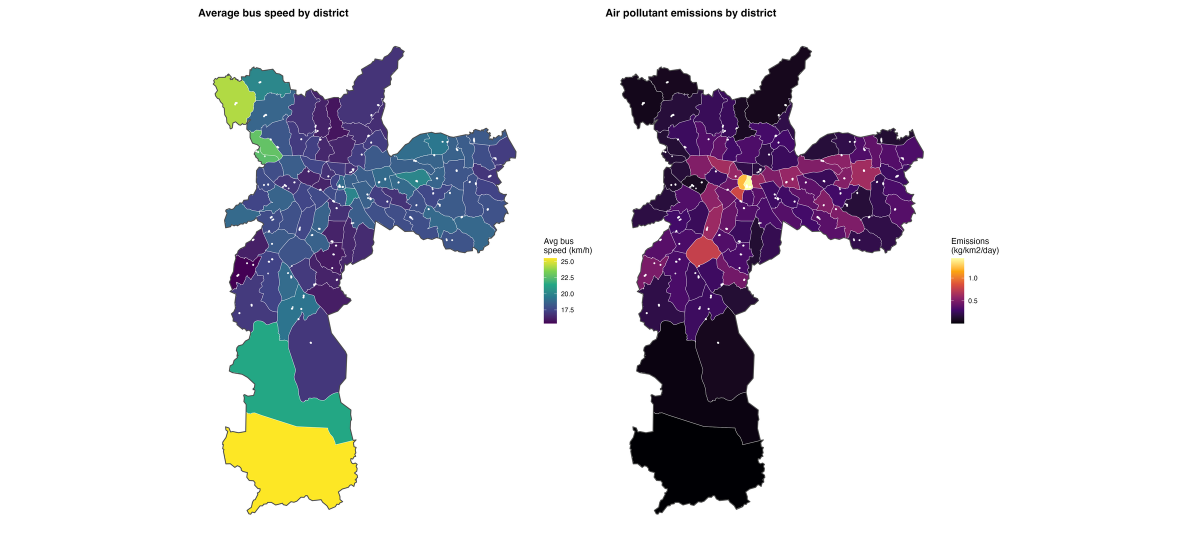}%
  }
  \vspace{6pt}
  \subfloat[Income and race]{%
    \includegraphics[width=0.48\textwidth]{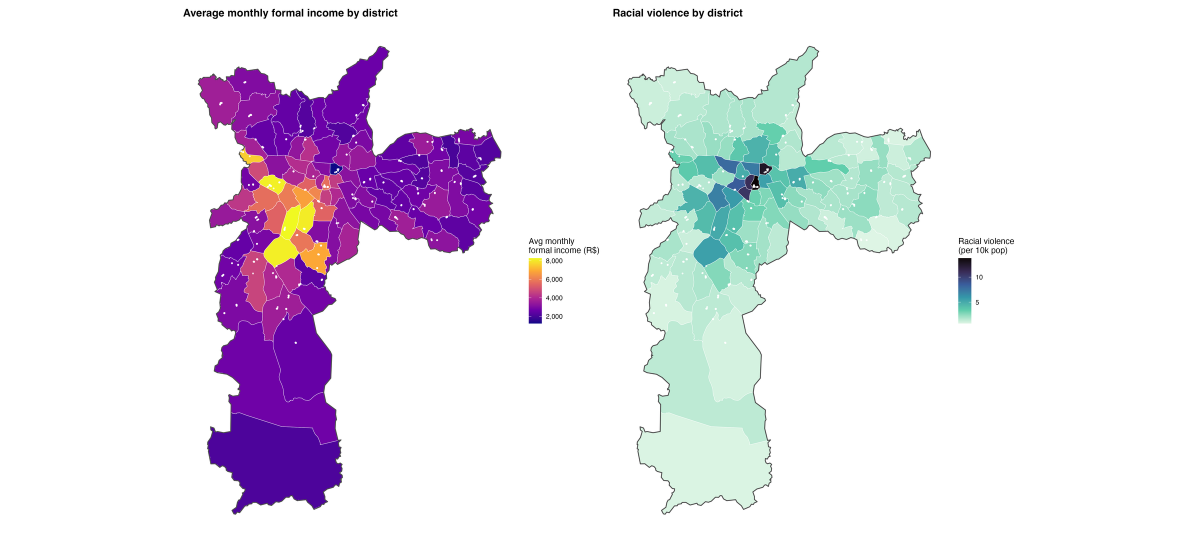}%
  }\hfill
  \subfloat[Social infrastructure]{%
    \includegraphics[width=0.48\textwidth]{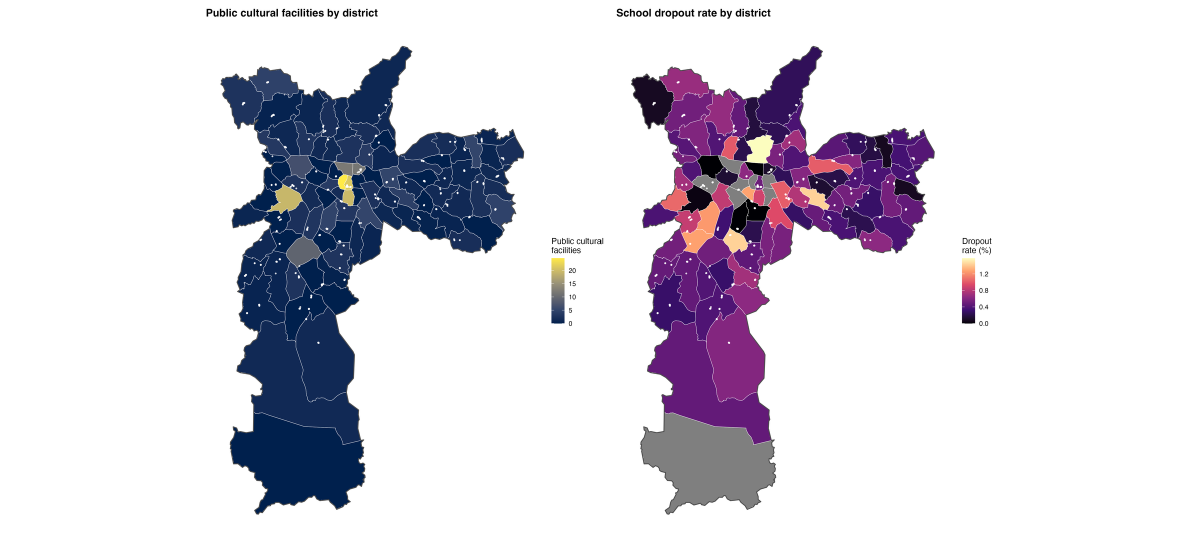}%
  }
  \caption{\textbf{Distribution of survey respondents across São Paulo City districts, overlaid on district-level inequality indicators from the Mapa da Desigualdade 2025.}
           White dots mark the GPS location of each of the 830 interviews with recorded coordinates (10 interviews have no coordinates); because respondents were intercepted in high-footfall public spaces, these are interview locations rather than places of residence. District shading shows indicators for the 96 districts of São Paulo City.
           \textbf{a}, Average bus speed (km\,h$^{-1}$) and emissions of atmospheric pollutants per unit area (kg\,km$^{-2}$\,day$^{-1}$).
           \textbf{b}, Average monthly income from formal employment (R\$) and racial violence (cases per 10,000 inhabitants).
           \textbf{c}, Public cultural facilities and school dropout rate in municipal primary schools (\%).
           Sources: Mapa da Desigualdade 2025 (Rede Nossa São Paulo); district boundaries from IBGE (2010) via the geobr package.}
  \label{fig:saopaulo_maps}\label{fig:ed_maps}
\end{edfigure}

\begin{edfigure}[htbp]
\centering\includegraphics[width=\textwidth,height=0.8\textheight,keepaspectratio]{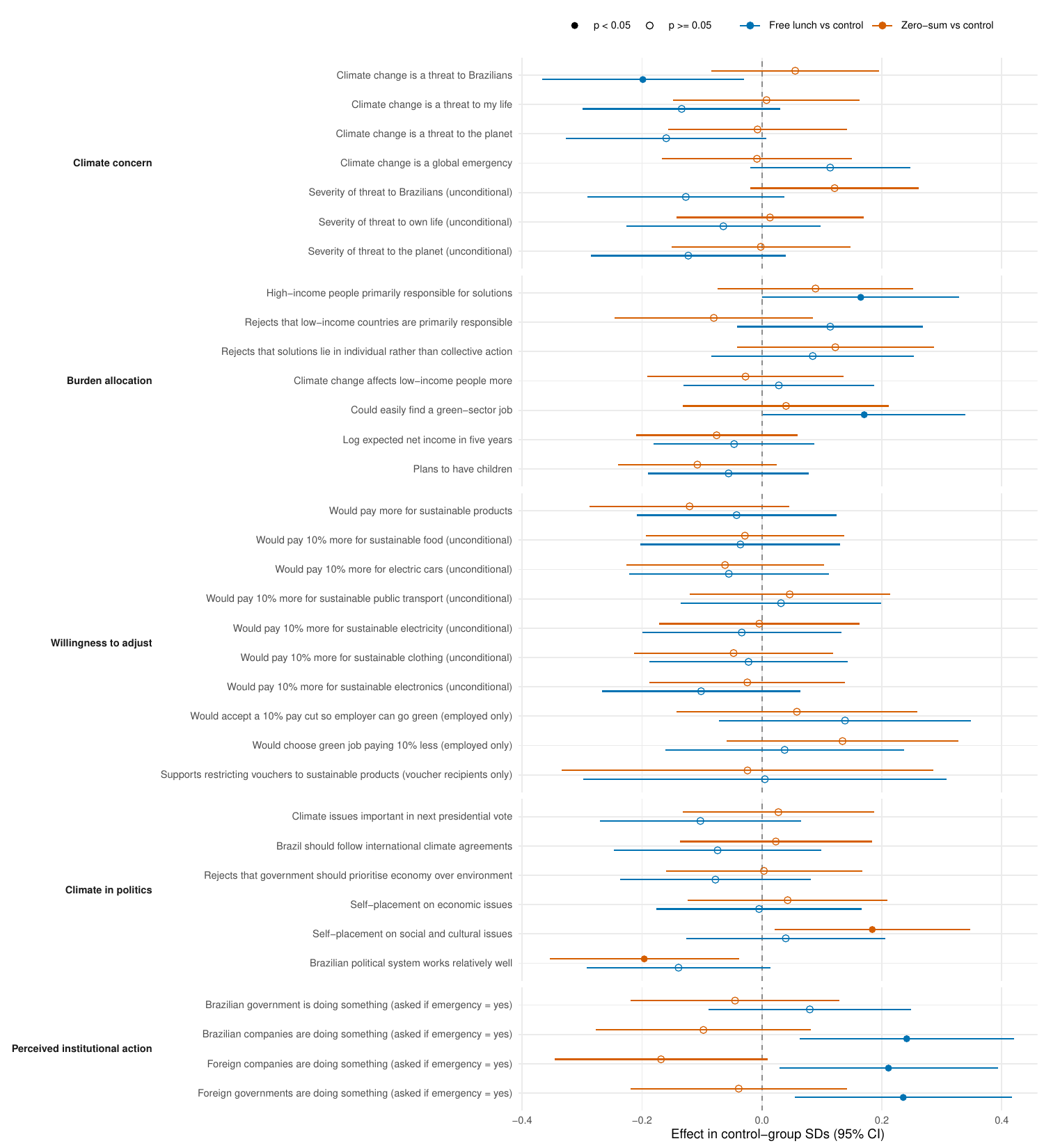}
\caption{\textbf{Effects of each video on all outcomes analysed.}
Effects relative to control, expressed in control-group standard deviations so that items on different scales can be compared. Points are OLS estimates with pre-treatment controls; bars are 95\% confidence intervals from HC2 robust standard errors. Filled points, $p < 0.05$; open points, $p \ge 0.05$. Vermillion, zero-sum versus control; blue, free lunch versus control. The ``pay 10\% more'' items are coded for all respondents (yes only if willing both to pay more for sustainable products and to pay 10\% more for the item). Perceived institutional action was asked only of respondents who called climate change a global emergency (see Methods). Items on pay cuts and green jobs were asked only of employed respondents, and the voucher item only of voucher recipients. $n = 254$--$837$ depending on the outcome; estimates in original units are in \cref{tab:ed_all_outcomes}.}
\label{fig:ed_all_outcomes}
\end{edfigure}

\begin{edfigure}[htbp]
\centering\includegraphics[width=\textwidth,height=0.8\textheight,keepaspectratio]{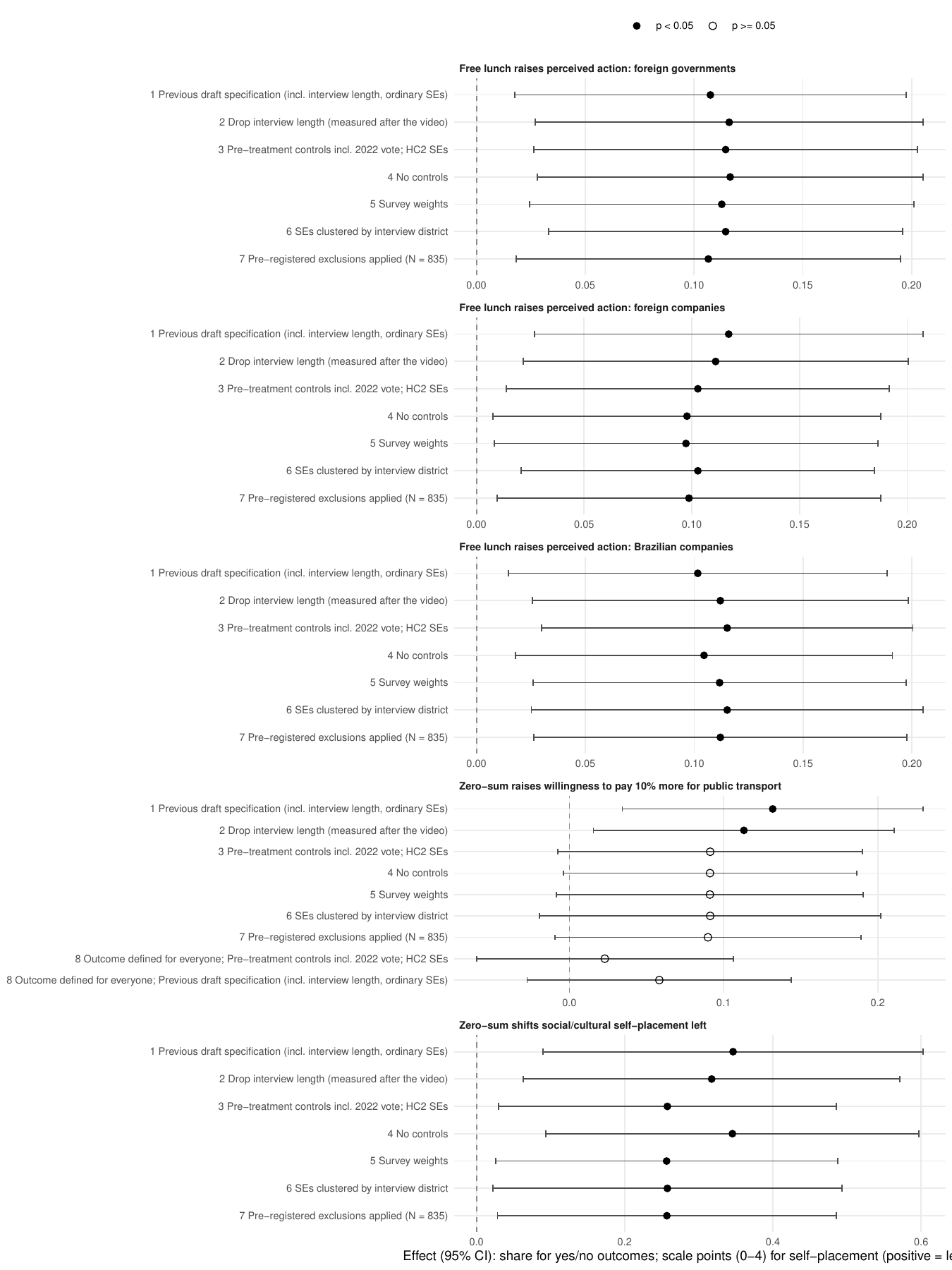}
\caption{\textbf{Robustness of the main findings to alternative specifications.}
Each panel is one finding reported in the main text; each row changes one analytical choice. Row 1 uses controls including interview duration, conventional standard errors. Row 2 drops interview duration, which is measured after treatment. Row 3 uses pre-treatment controls only, including the 2022 presidential vote, with HC2 robust standard errors. Row 4 has no controls. Row 5 applies the survey weights. Row 6 clusters standard errors by interview district. Row 7 applies the pre-registered exclusions ($n$ reduced by 5). Row 8 (public-transport finding only) uses the version of the outcome defined for all respondents. Points are estimates and bars 95\% confidence intervals; filled points, $p < 0.05$. Units are differences in shares for yes/no items, and scale points (0--4) for self-placement, where positive values indicate a shift to the left. $n = 539$--$816$.}
\label{fig:ed_robustness}
\end{edfigure}

\begin{edfigure}[htbp]
\centering\includegraphics[width=\textwidth]{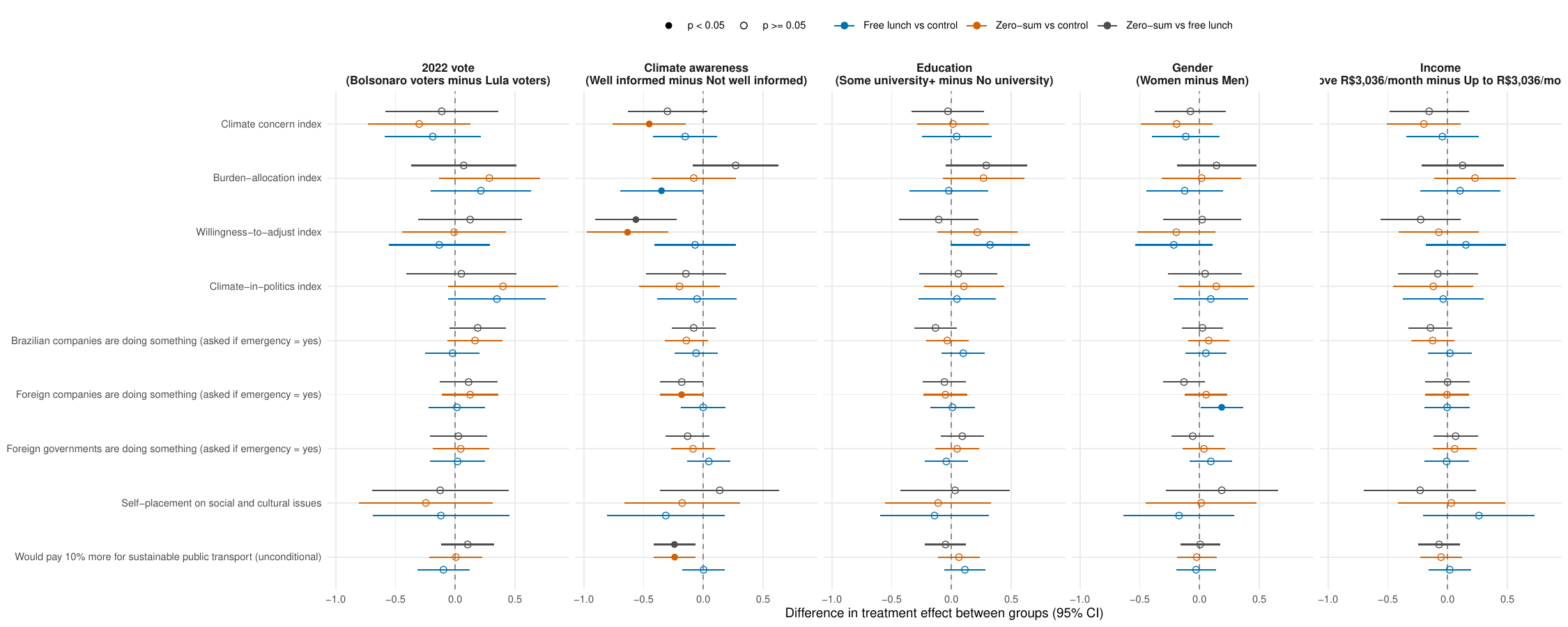}
\caption{\textbf{Tests of differences in treatment effects between groups.}
Each point is the difference in a treatment effect between two groups defined by a pre-treatment characteristic (the group named first minus the group named second in each panel header), from OLS models interacting treatment with the characteristic, with pre-treatment controls and HC2 robust standard errors; bars are 95\% confidence intervals. Filled points, $p < 0.05$; open points, $p \ge 0.05$. Vermillion, zero-sum versus control; blue, free lunch versus control; grey, zero-sum versus free lunch. Indices are in control-group standard deviations; other outcomes are in their original units.}
\label{fig:ed_heterogeneity_all}
\end{edfigure}

\begin{edtable}[htbp]
\centering
\caption{\textbf{Randomisation balance on pre-treatment characteristics.}
Means by arm. $p$ (equal means) is from an $F$-test of equal means across the three arms. Joint tests report Wald $\chi^2$ tests that the listed characteristics jointly predict assignment in each pairwise comparison (linear probability models, HC2 standard errors).}
\label{tab:ed_balance}
\scriptsize
\begin{tabular}{lcccc}
\hline\hline
 & Control & Zero-sum & Free lunch & $p$ (equal means) \\
\hline
Age (years) & 46.54 & 44.63 & 45.47 & 0.400 \\
Woman & 0.529 & 0.532 & 0.532 & 0.995 \\
Education (1--8) & 5.14 & 5.00 & 5.22 & 0.404 \\
Income band (0--8) & 2.43 & 2.29 & 2.22 & 0.177 \\
Income refused/don't know & 0.021 & 0.011 & 0.014 & 0.580 \\
Has children & 0.639 & 0.589 & 0.611 & 0.477 \\
Non-white & 0.596 & 0.593 & 0.582 & 0.938 \\
Employed & 0.721 & 0.729 & 0.654 & 0.101 \\
Well informed about climate change & 0.354 & 0.329 & 0.329 & 0.771 \\
Perceives climate change in daily life & 0.943 & 0.957 & 0.968 & 0.352 \\
Voted Lula (2022, second round) & 0.439 & 0.507 & 0.411 & 0.063 \\
Voted Bolsonaro (2022, second round) & 0.232 & 0.193 & 0.221 & 0.506 \\
\hline
\multicolumn{5}{l}{\textit{Joint test that the characteristics above predict assignment}} \\
Zero-sum vs Control & \multicolumn{3}{c}{$\chi^2$(12) = 9.38, $n$ = 560} & 0.670 \\
Free lunch vs Control & \multicolumn{3}{c}{$\chi^2$(12) = 13.26, $n$ = 560} & 0.350 \\
Zero-sum vs Free lunch & \multicolumn{3}{c}{$\chi^2$(12) = 17.73, $n$ = 560} & 0.124 \\
\hline
Respondents & 280 & 280 & 280 & \\
\hline\hline
\end{tabular}

\end{edtable}

\begin{edtable}[htbp]
\centering
\caption{\textbf{Effects on the pre-registered outcome indices.}
OLS estimates in control-group standard deviations with pre-treatment controls; 95\% confidence intervals from HC2 robust standard errors. RI $p$, randomisation-inference $p$-value from 2,000 re-randomisations preserving 280 respondents per arm. Index definitions are given in \cref{fig:preregistered}.}
\label{tab:ed_indices}
\scriptsize
\resizebox{\textwidth}{!}{\begin{tabular}{llccccc}
\hline\hline
Index & Contrast & Estimate & 95\% CI & $p$ & RI $p$ & $n$ \\
\hline
Climate concern index & Zero-sum vs control & 0.010 & [-0.142, 0.161] & 0.900 & 0.893 & 839 \\
 & Free lunch vs control & -0.002 & [-0.142, 0.138] & 0.980 & 0.983 & 839 \\
 & Zero-sum vs free lunch & 0.011 & [-0.137, 0.160] & 0.879 & 0.878 & 839 \\
Burden-allocation index & Zero-sum vs control & 0.044 & [-0.117, 0.206] & 0.591 & 0.616 & 840 \\
 & Free lunch vs control & 0.203 & [0.042, 0.364] & 0.014 & 0.018 & 840 \\
 & Zero-sum vs free lunch & -0.159 & [-0.323, 0.005] & 0.058 & 0.055 & 840 \\
Willingness-to-adjust index & Zero-sum vs control & -0.044 & [-0.207, 0.119] & 0.597 & 0.594 & 832 \\
 & Free lunch vs control & -0.013 & [-0.175, 0.150] & 0.879 & 0.873 & 832 \\
 & Zero-sum vs free lunch & -0.031 & [-0.196, 0.133] & 0.707 & 0.704 & 832 \\
Climate-in-politics index & Zero-sum vs control & 0.027 & [-0.131, 0.184] & 0.739 & 0.729 & 838 \\
 & Free lunch vs control & -0.127 & [-0.282, 0.028] & 0.108 & 0.105 & 838 \\
 & Zero-sum vs free lunch & 0.154 & [-0.002, 0.309] & 0.053 & 0.050 & 838 \\
\hline\hline
\end{tabular}
}
\end{edtable}

\begin{edtable}[htbp]
\centering
\caption{\textbf{Effects on all outcomes analysed.}
OLS estimates in each outcome's own units, with pre-treatment controls; HC2 robust standard errors in parentheses. $^{*}p<0.05$. Coding and question routing are described in Methods.}
\label{tab:ed_all_outcomes}
\tiny
\resizebox{\textwidth}{!}{\begin{tabular}{p{6.4cm}lcccc}
\hline\hline
Outcome & Scale & Zero-sum vs control & Free lunch vs control & Zero-sum vs free lunch & $n$ \\
\hline
\multicolumn{6}{l}{\textit{Climate concern}} \\
Climate change is a threat to Brazilians & 0/1 & 0.014 (0.018) & -0.050$^{*}$ (0.022) & 0.064$^{*}$ (0.021) & 834 \\
Climate change is a threat to my life & 0/1 & 0.002 (0.025) & -0.042 (0.026) & 0.044 (0.026) & 832 \\
Climate change is a threat to the planet & 0/1 & -0.002 (0.016) & -0.034 (0.018) & 0.032 (0.018) & 836 \\
Climate change is a global emergency & 0/1 & -0.002 (0.022) & 0.031 (0.019) & -0.033 (0.020) & 827 \\
Severity of threat to Brazilians (unconditional) & 0-3 & 0.098 (0.058) & -0.103 (0.067) & 0.200$^{*}$ (0.066) & 830 \\
Severity of threat to own life (unconditional) & 0-3 & 0.013 (0.076) & -0.062 (0.079) & 0.074 (0.081) & 832 \\
Severity of threat to the planet (unconditional) & 0-3 & -0.001 (0.053) & -0.085 (0.057) & 0.084 (0.057) & 834 \\
\multicolumn{6}{l}{\textit{Burden allocation}} \\
High-income people primarily responsible for solutions & 0-4 & 0.145 (0.135) & 0.268$^{*}$ (0.136) & -0.123 (0.140) & 835 \\
Rejects that low-income countries are primarily responsible & 0-4 & -0.120 (0.126) & 0.170 (0.118) & -0.289$^{*}$ (0.121) & 825 \\
Rejects that solutions lie in individual rather than collective action & 0-4 & 0.203 (0.139) & 0.141 (0.143) & 0.063 (0.144) & 828 \\
Climate change affects low-income people more & 0-4 & -0.043 (0.130) & 0.044 (0.127) & -0.087 (0.132) & 837 \\
Could easily find a green-sector job & 0/1 & 0.020 (0.044) & 0.085$^{*}$ (0.043) & -0.065 (0.044) & 790 \\
Log expected net income in five years & log R\$ & -0.063 (0.057) & -0.039 (0.057) & -0.024 (0.058) & 690 \\
Plans to have children & 0/1 & -0.046 (0.029) & -0.024 (0.029) & -0.022 (0.031) & 820 \\
\multicolumn{6}{l}{\textit{Willingness to adjust}} \\
Would pay more for sustainable products & 0/1 & -0.055 (0.039) & -0.019 (0.039) & -0.036 (0.040) & 820 \\
Would pay 10\% more for sustainable food (unconditional) & 0/1 & -0.014 (0.042) & -0.018 (0.042) & 0.004 (0.042) & 818 \\
Would pay 10\% more for electric cars (unconditional) & 0/1 & -0.031 (0.042) & -0.028 (0.042) & -0.003 (0.042) & 817 \\
Would pay 10\% more for sustainable public transport (unconditional) & 0/1 & 0.023 (0.042) & 0.016 (0.042) & 0.007 (0.042) & 816 \\
Would pay 10\% more for sustainable electricity (unconditional) & 0/1 & -0.002 (0.043) & -0.017 (0.042) & 0.015 (0.042) & 817 \\
Would pay 10\% more for sustainable clothing (unconditional) & 0/1 & -0.024 (0.042) & -0.011 (0.042) & -0.012 (0.042) & 814 \\
Would pay 10\% more for sustainable electronics (unconditional) & 0/1 & -0.012 (0.042) & -0.051 (0.042) & 0.038 (0.042) & 816 \\
Would accept a 10\% pay cut so employer can go green (employed only) & 0/1 & 0.028 (0.049) & 0.066 (0.051) & -0.038 (0.051) & 566 \\
Would choose green job paying 10\% less (employed only) & 0/1 & 0.067 (0.049) & 0.019 (0.050) & 0.048 (0.050) & 567 \\
Supports restricting vouchers to sustainable products (voucher recipients only) & 0/1 & -0.012 (0.076) & 0.002 (0.074) & -0.014 (0.075) & 254 \\
\multicolumn{6}{l}{\textit{Climate in politics}} \\
Climate issues important in next presidential vote & 0-4 & 0.038 (0.113) & -0.143 (0.119) & 0.181 (0.118) & 827 \\
Brazil should follow international climate agreements & 0-4 & 0.030 (0.105) & -0.095 (0.113) & 0.125 (0.113) & 820 \\
Rejects that government should prioritise economy over environment & 0-4 & 0.004 (0.114) & -0.106 (0.110) & 0.110 (0.110) & 829 \\
Self-placement on economic issues & 0-4 & 0.062 (0.122) & -0.007 (0.126) & 0.069 (0.125) & 740 \\
Self-placement on social and cultural issues & 0-4 & 0.258$^{*}$ (0.116) & 0.055 (0.118) & 0.202 (0.121) & 747 \\
Brazilian political system works relatively well & 0-4 & -0.293$^{*}$ (0.120) & -0.208 (0.117) & -0.085 (0.113) & 834 \\
\multicolumn{6}{l}{\textit{Perceived institutional action}} \\
Brazilian government is doing something (asked if emergency = yes) & 0/1 & -0.022 (0.044) & 0.040 (0.043) & -0.062 (0.044) & 739 \\
Brazilian companies are doing something (asked if emergency = yes) & 0/1 & -0.047 (0.044) & 0.115$^{*}$ (0.043) & -0.162$^{*}$ (0.045) & 725 \\
Foreign companies are doing something (asked if emergency = yes) & 0/1 & -0.082 (0.044) & 0.103$^{*}$ (0.045) & -0.185$^{*}$ (0.045) & 693 \\
Foreign governments are doing something (asked if emergency = yes) & 0/1 & -0.019 (0.045) & 0.115$^{*}$ (0.045) & -0.133$^{*}$ (0.045) & 711 \\
\hline\hline
\end{tabular}
}
\end{edtable}

\begin{edtable}[htbp]
\centering
\caption{\textbf{Results significant before correction for multiple testing.}
Every result with $p < 0.05$ in \cref{tab:ed_indices}, \cref{tab:ed_all_outcomes} and \cref{fig:ed_heterogeneity_all}, with its $q$-value: the $p$-value adjusted with the Benjamini--Hochberg false-discovery-rate procedure. $q$-values are computed separately within each set of tests (12 index tests; 102 individual-outcome tests; 135 tests of differences between groups). A result with $q < 0.05$ remains significant when the false discovery rate is held at 5\%. For differences between groups, the result names the grouping and the outcome.}
\label{tab:ed_multiple_testing}
\scriptsize
\resizebox{\textwidth}{!}{\begin{tabular}{p{9cm}lcc}
\hline\hline
Result & Contrast & $p$ & $q$ \\
\hline
\multicolumn{4}{l}{\textit{Pre-registered indices (12 tests)}} \\
Burden-allocation index & Free lunch vs control & 0.014 & 0.163 \\
\multicolumn{4}{l}{\textit{Individual outcomes (102 tests)}} \\
Climate change is a threat to Brazilians & Free lunch vs control & 0.021 & 0.211 \\
Climate change is a threat to Brazilians & Zero-sum vs free lunch & 0.002 & 0.062 \\
Severity of threat to Brazilians (unconditional) & Zero-sum vs free lunch & 0.003 & 0.062 \\
High-income people primarily responsible for solutions & Free lunch vs control & 0.050 & 0.362 \\
Rejects that low-income countries are primarily responsible & Zero-sum vs free lunch & 0.017 & 0.194 \\
Brazilian companies are doing something (asked if emergency = yes) & Free lunch vs control & 0.008 & 0.140 \\
Brazilian companies are doing something (asked if emergency = yes) & Zero-sum vs free lunch & $<$0.001 & 0.017 \\
Foreign companies are doing something (asked if emergency = yes) & Free lunch vs control & 0.023 & 0.217 \\
Foreign companies are doing something (asked if emergency = yes) & Zero-sum vs free lunch & $<$0.001 & 0.005 \\
Foreign governments are doing something (asked if emergency = yes) & Free lunch vs control & 0.011 & 0.159 \\
Foreign governments are doing something (asked if emergency = yes) & Zero-sum vs free lunch & 0.003 & 0.062 \\
Self-placement on social and cultural issues & Zero-sum vs control & 0.027 & 0.229 \\
Brazilian political system works relatively well & Zero-sum vs control & 0.015 & 0.189 \\
Could easily find a green-sector job & Free lunch vs control & 0.048 & 0.362 \\
\multicolumn{4}{l}{\textit{Differences between groups (135 tests)}} \\
Climate awareness: Climate concern index & Zero-sum vs control & 0.004 & 0.173 \\
Climate awareness: Burden-allocation index & Free lunch vs control & 0.048 & 0.760 \\
Climate awareness: Willingness-to-adjust index & Zero-sum vs control & $<$0.001 & 0.040 \\
Climate awareness: Willingness-to-adjust index & Zero-sum vs free lunch & 0.001 & 0.082 \\
Climate awareness: Foreign companies are doing something (asked if emergency = yes) & Zero-sum vs control & 0.046 & 0.760 \\
Gender: Foreign companies are doing something (asked if emergency = yes) & Free lunch vs control & 0.042 & 0.760 \\
Climate awareness: Would pay 10\% more for sustainable public transport (unconditional) & Zero-sum vs free lunch & 0.007 & 0.201 \\
Climate awareness: Would pay 10\% more for sustainable public transport (unconditional) & Zero-sum vs control & 0.007 & 0.201 \\
\hline\hline
\end{tabular}
}
\end{edtable}

\clearpage

\section{Supplementary Information}

\subsection*{Video transcripts}

We report below the English translation of the Prompt used to generate our videos in \textit{\href{https://invideo.io/}{Invideo AI}}. Videos were generated in Brazilian Portuguese.

\bigskip

\textbf{\textit{ZERO SUM}}

\bigskip

\noindent [Opening Scene: Somber music, images of factories shutting down, workers leaving shifts, wind turbines in the background in Brazil]

\smallskip

\noindent Narrator (serious, direct tone): The transition to a low-carbon economy is necessary. But it is also one of the most costly and complex transformations in modern history. [Cut to images of infrastructure works, thermal power plant dismantling, protests in European cities]

\smallskip

\noindent We are talking about trillions of dollars in investment. And not only to generate clean energy, but to transform entire industries, change transportation systems, and redesign our cities. [Cut to infographics showing rising costs, energy bills, public debt in Brazil]

\smallskip

\noindent These costs are not abstract. They fall on governments, businesses, and above all on the population, in the form of higher taxes, more expensive energy, and a rising cost of living. [Cut to families struggling to pay bills, supermarkets with elevated prices in Brazil]

\smallskip

\noindent Rapid and poorly planned transitions can cause energy inflation, disrupt production chains, and widen social inequality. [Cut to small towns with closed factories, job queues in Brazil]

\smallskip

\noindent Millions of people today work in sectors tied to fossil fuels. Without concrete just transition policies, these people lose more than their jobs. They lose their future. [Cut to large-scale mining, devastated areas, contaminated rivers in Brazil]

\smallskip

\noindent Even "green" solutions carry environmental costs. The race for critical minerals for batteries and wind turbines is generating deforestation, social conflict, and exploitation in vulnerable countries. [Cut to animation showing timeline of an accelerated transition, with negative impacts accumulating in Brazil]

\smallskip

\noindent A climate transition carried out in haste, without global coordination and without social support, can spiral out of control. It can deepen existing crises. Economic, social, and environmental.

\smallskip

\noindent [Final Scene:  Muffled sound, images of empty streets, cities at a standstill, tense atmosphere in Brazil]

\smallskip

\noindent  Narrator (long pause, grave tone): The climate crisis is real. But a poorly managed transition... May create an even greater crisis.

\bigskip

\textit{\textbf{FREE LUNCH}}

\bigskip

\noindent [Opening Scene: Uplifting music, images of the sun rising over solar farms and bustling cities in Brazil]

\smallskip

\noindent Narrator (optimistic, confident tone): Tackling climate change is not only a challenge. It is one of the greatest economic opportunities of our time. [Cut to images of workers installing solar panels, wind turbines spinning, clean technology laboratories in Brazil]

\smallskip

\noindent Across the world, the transition to clean energy is already creating millions of new jobs. Solar, wind, electric vehicles, batteries, and energy efficiency are driving a new industrial revolution. [Cut to training programmes, young people learning technical skills in Brazil]

\smallskip

\noindent And it is not just about engineers or scientists. The green economy needs electricians, construction workers, designers, logistics managers, and many other professionals. [Cut to animations showing job creation versus decline in fossil fuels in Brazil]

\smallskip

\noindent For every job lost in fossil fuels, several new ones can emerge in the clean energy sector — if we invest with intelligence and planning. [Cut to cities modernising buildings, expanding public transport in Brazil]

\smallskip

\noindent Decarbonising our cities means retrofitting homes, improving public transport, and building smarter infrastructure, creating thousands of local jobs while simultaneously reducing emissions and energy bills.
[Cut to farmers using regenerative practices, sustainable food systems in Brazil]

\smallskip

\noindent Even in agriculture, sustainable practices can boost productivity, restore soil health, and open markets for more responsibly produced goods.
[Cut to clean air in cities, children playing outdoors in good health in Brazil]

\smallskip

\noindent And the benefits extend beyond the economy. Cleaner air, healthier communities, and more resilient ecosystems are gains for everyone.
[Cut to young entrepreneurs, green startups, diverse teams working together in Brazil]

\smallskip

\noindent Around the world, entrepreneurs and innovators are leading this new wave of climate solutions. The transition is a chance to reinvent industries, reduce inequalities, and build a better future for everyone.
[Final Scene: Diverse people working together, smiling, green cities thriving in Brazil]

\smallskip

\noindent Narrator: Climate action is not a burden. It is an investment in a cleaner, fairer future full of opportunity. [Final text on screen]

\smallskip

\noindent The climate crisis is real. So is the opportunity.

\subsection*{Descriptive statistics}

\begin{sitable}[htbp]
\centering
\scriptsize
\caption{Descriptive Statistics by Video Group}
\label{tab:descriptives_video_aer}
\begin{tabular}{lcccccc}
\hline\hline
 & \multicolumn{2}{c}{Zero sum} & \multicolumn{2}{c}{Free lunch} & \multicolumn{2}{c}{Control} \\
 & Mean & SD & Mean & SD & Mean & SD \\
\hline
Age & 44.63 & 16.03 & 45.47 & 16.71 & 46.54 & 17.36 \\
Gender & 0.53 & 0.50 & 0.53 & 0.50 & 0.53 & 0.50 \\
Education & 5.00 & 1.98 & 5.22 & 1.87 & 5.14 & 1.88 \\
Income & 2.45 & 1.24 & 2.41 & 1.27 & 2.62 & 1.39 \\
Children & 0.59 & 0.49 & 0.61 & 0.49 & 0.64 & 0.48 \\
Race/Colour & 0.59 & 0.49 & 0.58 & 0.49 & 0.60 & 0.49 \\
\hline\hline
\end{tabular}

\begin{flushleft}
\footnotesize
\textit{Notes}: Means and standard deviations (SD) are reported for each variable by video group. Age is measured as a continuous variable. Gender is coded as 1 for women and 0 for men. Education consists of an eight-point ordered scale ranging from illiterate to Master’s or PhD. Income is monthly, net of taxes, and measured on an eight-point scale ranging from R\$ 1.518,00 or less to R\$ 75,901.00 or more. The children indicator equals 1 for respondents with children and 0 otherwise. Race/colour is coded as 1 for non-white respondents and 0 for white respondents.
\end{flushleft}
\end{sitable}

\begin{sitable}[tbp]
\centering
\scriptsize
\caption{Descriptive Statistics of \textit{Evaluative Outcomes} by Video Group}
\label{tab:descriptives_climate_video}
\begin{tabular}{p{7cm}cccccc}
\hline\hline
 & \multicolumn{2}{c}{Zero sum} & \multicolumn{2}{c}{Free lunch} & \multicolumn{2}{c}{Control} \\
 & Mean & SD & Mean & SD & Mean & SD \\
\hline
Is climate change a threat to Brazilians? & 0.957 & 0.204 & 0.899 & 0.302 & 0.932 & 0.252 \\
Is climate change a threat to your life? & 0.906 & 0.293 & 0.867 & 0.340 & 0.892 & 0.311 \\
Is climate change a threat to the planet? & 0.961 & 0.195 & 0.932 & 0.252 & 0.953 & 0.212 \\
Is climate change a global emergency? & 0.928 & 0.260 & 0.960 & 0.195 & 0.919 & 0.273 \\
Is the Brazilian government doing anything to address climate change? & 0.411 & 0.493 & 0.460 & 0.499 & 0.427 & 0.496 \\
Are Brazilian companies doing anything to address climate change? & 0.298 & 0.458 & 0.452 & 0.499 & 0.347 & 0.477 \\
Are foreign companies doing anything to address climate change? & 0.301 & 0.460 & 0.481 & 0.501 & 0.383 & 0.487 \\
Are foreign governments doing anything to address climate change? & 0.369 & 0.484 & 0.496 & 0.501 & 0.379 & 0.486 \\
Finding solutions to climate change is primarily the responsibility of high-income people & 2.209 & 1.639 & 2.223 & 1.680 & 1.975 & 1.626 \\
Finding solutions to climate change is primarily the responsibility of low-income countries & 1.267 & 1.583 & 0.968 & 1.376 & 1.135 & 1.490 \\
Solutions to climate change lie in individual rather than collective action & 1.876 & 1.656 & 1.906 & 1.697 & 2.079 & 1.662 \\
Climate change affects low-income people more than high-income people & 3.151 & 1.260 & 3.204 & 1.219 & 3.147 & 1.222 \\
The Brazilian political system works relatively well & 0.996 & 1.408 & 1.036 & 1.357 & 1.235 & 1.494 \\
Decisions from international climate agreements should be followed by the Brazilian government & 3.269 & 1.217 & 3.114 & 1.403 & 3.198 & 1.282 \\
The Brazilian government should prioritize the economy over the environment & 3.133 & 1.344 & 3.240 & 1.279 & 3.116 & 1.365 \\
\hline\hline
\end{tabular}

\begin{flushleft}
\footnotesize
\textit{Notes}: Means and standard deviations (SD) are reported for each variable by video group. \textit{Evaluative outcomes} correspond to questions that assess respondents’ beliefs, perceptions, or evaluations of external actors and aggregate outcomes. Variables in a five-point ordered scale are: (i) Finding solutions to climate change is primarily the responsibility of high-income people, (ii) Finding solutions to climate change is primarily the responsibility of low-income countries, (iii) Solutions to climate change lie in individual rather than collective action, (iv) Climate change affects low-income people more than high-income people, and (v) Decisions from international climate agreements should be followed by the Brazilian government. The remaining variables are coded as 1 for affirmative responses and 0 for negative responses.
\end{flushleft}

\end{sitable}

\begin{sitable}[htbp]
\centering
\scriptsize
\caption{Descriptive Statistics of \textit{Behavioural Outcomes} by Video Group}
\label{tab:descriptives_income_green_video}
\begin{tabular}{p{7cm}cccccc}
\hline\hline
 & \multicolumn{2}{c}{Zero sum} & \multicolumn{2}{c}{Free lunch} & \multicolumn{2}{c}{Control} \\
 & Mean & SD & Mean & SD & Mean & SD \\
\hline
In five years, what do you expect your net individual income to be? 
& 8.770 & 0.812 & 8.796 & 0.842 & 8.875 & 0.827 \\

Do you think you would easily be able to find employment in the green sector? 
& 0.460 & 0.499 & 0.521 & 0.501 & 0.439 & 0.497 \\

Would you be willing to pay more for environmentally sustainable products? 
& 0.656 & 0.476 & 0.689 & 0.464 & 0.701 & 0.459 \\

Would you accept a 10\% income reduction for the environment? 
& 0.379 & 0.487 & 0.408 & 0.493 & 0.344 & 0.476 \\

Between a conventional job that pays more and a green one that pays 10\% less, which would you choose? 
& 0.646 & 0.479 & 0.609 & 0.489 & 0.565 & 0.497 \\

Would you support restricting food or meal vouchers only to environmentally sustainable products? 
& 0.341 & 0.477 & 0.369 & 0.485 & 0.364 & 0.484 \\

On a scale from 1 (``left-wing'') to 5 (``right-wing''), where do you place yourself on economic issues? 
& 3.004 & 1.447 & 3.126 & 1.478 & 3.157 & 1.441 \\

On a scale from 1 (``left-wing'') to 5 (``right-wing''), where do you place yourself on social and cultural issues? 
& 2.888 & 1.460 & 3.133 & 1.446 & 3.233 & 1.401 \\

In the next presidential election, climate issues will be important in my choice of candidates 
& 3.217 & 1.363 & 3.011 & 1.476 & 3.117 & 1.391 \\

Do you plan to have one or more children in the future? 
& 0.219 & 0.415 & 0.236 & 0.425 & 0.244 & 0.430 \\
\hline\hline
\end{tabular}

\begin{flushleft}
\footnotesize
\textit{Notes}: Means and standard deviations (SD) are reported for each variable by VIDEO group. Expected income is measured as the natural logarithm of declared net monthly income. Variables in a five-point ordered scale are: (i) Where do you place yourself on economic issues? (ii) Where do you place yourself on social and cultural issues? (iii) In the next presidential election, climate issues will be
important in my choice of candidates. The remaining variables are coded as 1 for affirmative responses and 0 for negative responses.
\end{flushleft}
\end{sitable}

\begin{sitable}[htbp]
\centering
\scriptsize
\caption{Pre-Treatment Balance Regressions by Video Assignment}
\label{tab:balance_video_compact}
\begin{tabular}{lcccccccc}
\hline\hline
 & (1) & (2) & (3) & (4) & (5) & (6) & (7) & (8) \\
 & Control & Zero sum & Free lunch & Full Sample & Control & Zero sum & Free lunch & Full Sample \\
\hline
Age 
 & -0.0010 & -0.0006 & -0.0009 & -0.0009 
 & -0.0011 & -0.0010 & -0.0011 & -0.0011* \\
 & (0.0008) & (0.0008) & (0.0007) & (0.0005) 
 & (0.0010) & (0.0009) & (0.0008) & (0.0005) \\

Gender 
 & 0.0345 & 0.0196 & 0.0135 & 0.0224 
 & 0.0340 & 0.0217 & 0.0198 & 0.0259 \\
 & (0.0279) & (0.0243) & (0.0209) & (0.0141) 
 & (0.0308) & (0.0260) & (0.0235) & (0.0153) \\

Education 
 & 0.0106 & 0.0059 & 0.0131* & 0.0098* 
 & 0.0091 & 0.0086 & 0.0106 & 0.0087 \\
 & (0.0076) & (0.0064) & (0.0059) & (0.0038) 
 & (0.0103) & (0.0083) & (0.0075) & (0.0049) \\

Log (Net) Income
 & --- & --- & --- & --- 
 & 0.0055 & -0.0042 & 0.0192 & 0.0065 \\
 & --- & --- & --- & --- 
 & (0.0129) & (0.0126) & (0.0102) & (0.0068) \\

Children 
 & --- & --- & --- & --- 
 & -0.0067 & 0.0261 & 0.0073 & 0.0092 \\
 & --- & --- & --- & --- 
 & (0.0341) & (0.0291) & (0.0277) & (0.0174) \\

Race / Colour 
 & --- & --- & --- & --- 
 & 0.0475 & -0.0016 & 0.0169 & 0.0194 \\
 & --- & --- & --- & --- 
 & (0.0314) & (0.0263) & (0.0239) & (0.0155) \\

Constant 
 & 0.9187* & 0.9428* & 0.9320* & 0.9331* 
 & 0.8935* & 0.9421* & 0.8907* & 0.9166* \\
 & (0.0616) & (0.0575) & (0.0510) & (0.0328) 
 & (0.0743) & (0.0642) & (0.0618) & (0.0381) \\

$R^2$ 
 & 0.0221 & 0.0094 & 0.0337 & 0.0194 
 & 0.0314 & 0.0162 & 0.0533 & 0.0247 \\

Observations 
 & 280 & 280 & 280 & 840 
 & 255 & 259 & 254 & 768 \\
\hline\hline
\end{tabular}

\begin{flushleft}
\footnotesize
\textit{Notes}: OLS estimates. Dependent variable: Positive responses to the question, 
\textit{Based on what you observe in your daily life, do you think the planet is experiencing climate change or not?} Age is measured as a continuous variable. Gender is coded as 1 for women and 0 for men. Education consists of an eight-point ordered scale ranging from illiterate to Master’s or PhD. Income is monthly, net of taxes, and measured on an eight-point scale ranging from R\$ 1.518,00 or less to R\$ 75,901.00 or more. The children indicator equals 1 for respondents with children and 0 otherwise. Race/colour is coded as 1 for non-white respondents and 0 for white respondents. Robust standard errors in parentheses.
$^{*}p<0.05$.
Positive coefficients indicate stronger agreement with the perception of climate change.
\end{flushleft}
\end{sitable}


\end{document}